\documentclass[11pt,letterpaper]{article}
\usepackage[margin=0.7in]{geometry}
\usepackage{amsmath,amssymb,booktabs,array}
\usepackage[colorlinks=true,linkcolor=black,citecolor=black,urlcolor=blue]{hyperref}
\numberwithin{equation}{subsection}
\renewcommand{\theequation}{\ifnum\value{subsection}=0 \thesection.\arabic{equation}\else\thesubsection.\arabic{equation}\fi}
\newcommand{\Tr}{\mathrm{T}}

\usepackage{mathrsfs}
\begin{document}
\begin{titlepage}
\centering
\vspace*{0.38in}
{\Large\bfseries Thinking About A Feynman Puzzle\par}
\vspace{0.65in}
{\Large S. James Gates, Jr.$^{\ast,a,b}$\par}
\vspace{0.28in}
{\large\itshape $^a$University of Maryland, Department of Physics\\ J. S. Toll Hall, Room 1117, College Park, MD 20742, USA\par}
\vspace{0.16in}
{\large\itshape $^b$University of Maryland, School of Public Policy\\ T. Marshall Hall, Room 2223, College Park, MD 20742, USA\par}
\vfill
\begin{minipage}{0.76\textwidth}
\begin{center} ABSTRACT\end{center}
The question of why half-integral spin is associated with Fermi--Dirac statistics, emphasized by Feynman in his lectures, is revisited from the perspective of the inverse problem of the calculus of variations. Beginning with first-order equations rather than an assumed action, we use the Vainberg homotopy construction to examine the consequences of assigning commuting or anticommuting components to a real spinor. In two and four spacetime dimensions we classify the constant matrix multipliers that render the Majorana--Dirac equations variational. For a minimal massive real spinor, only the odd assignment admits such a multiplier in either dimension. A massless four-dimensional commuting realization exists, but its canonical energy is unbounded below. Standard graded quantization connects the surviving fermionic formulation to exclusion. The analysis provides a restricted pedagogical route to the spin--statistics connection, not a replacement for the general quantum field-theoretic theorem.

\par\medskip
\noindent{\bf Keywords:} Spin--statistics connection, Vainberg construction, Helmholtz conditions, inverse variational problem, Majorana spinors, Fermi--Dirac statistics, Clifford algebras, energy positivity, fractional statistics.
\end{minipage}
\vfill
\begin{flushleft}\rule{0.4\textwidth}{0.4pt}\\[-2pt] $^\ast$\href{mailto:gatess@umd.edu}{gatess@umd.edu}\end{flushleft}
\end{titlepage}
\setcounter{page}{2}
\tableofcontents
\newpage
\section{Introduction}
$~~~~$ A story told by the Caltech physicist David L. Goodstein provides the motivation for the title of this work. Goodstein once asked Richard P. Feynman to explain why spin-one-half particles obey Fermi--Dirac statistics. Feynman undertook to prepare a lecture suitable for freshmen. A few days later, he returned to Goodstein and acknowledged that he had been unable to do so, concluding: ``I couldn't reduce it to the freshman level. That means we don't really understand it'' \cite{Goodstein}.

It is this challenge, rather than the absence of an established theorem, that motivates the present investigation. The aim is to examine whether an elementary observation about the calculus of variations can illuminate the relationship between spinorial degrees of freedom and anticommutativity.

During the fall of 1979, I was invited to Caltech by John Schwarz in the capacity of a ``Visiting Associate in Theoretical Physics'' for a couple of months \cite{B} to work on the ``off-shell 4d, $N$ = 4 SUSY Yang-Mills problem.\footnote{This problem remains unsolved to this day.}''  Subsequently, in the period 1980--1982, along with my close collaborator at Harvard, Warren Siegel, I held a postdoctoral appointment \cite{C} in theoretical physics at the California Institute of Technology, in the research group whose principal faculty members included Richard P. Feynman and Murray Gell-Mann \cite{A}.  During this period, I had a few interactions with Feynman himself\footnote{These are stories for another time.} and thus this exchange between Goodstein and Feynman is of some interest to me and I have an observation to make in this context.

In the fourth chapter of the third volume of \emph{The Feynman Lectures on Physics}, Feynman, Leighton, and Sands raise a question that is easy to formulate but difficult to answer at an elementary level: why do particles with half-integral spin obey Fermi--Dirac statistics while those with integral spin obey Bose--Einstein statistics \cite{Feynman}? The established spin--statistics theorem of relativistic quantum field theory is not in dispute \cite{Pauli}. The difficulty lies in finding a transparent way to understand the origin of the distinction.

The variational approach to this question has a substantial history. Schwinger's quantum action principle and subsequent investigations by Sudarshan and collaborators make the symmetry properties of first-order kinetic bilinears central to the discussion \cite{Schwinger,Duck,Shaji}. In particular, the 1998 article of Duck and Sudarshan in the \emph{American Journal of Physics} explicitly addresses the search for an accessible explanation. The present work approaches related issues from the reverse direction: rather than assume an action and investigate its symmetry, we begin with an equation of motion and ask which algebraic assignments allow its reconstruction as an Euler--Lagrange equation.

\section{Motivation and the inverse variational problem}
\subsection{The Vainberg construction}
$~~~~~$The usual direction of a variational calculation starts with an action and ends with equations of motion. The inverse direction begins with a specified differential expression $\mathcal E_A[\Phi]$ and asks whether it is a variational derivative. A radial homotopy, associated with the work of Vainberg \cite{Vainberg}, provides the candidate
\begin{equation}
 S[\Phi]=\int d^Dx\int_0^1d\lambda\,\Phi_A\mathcal E_A[\lambda\Phi] ~~.
\end{equation}
This expression does not automatically solve the inverse problem. Its variation must be checked; the relevant conditions are the Helmholtz conditions. We take variations to vanish at the boundary, and use left-ordered variations throughout. For a homogeneous linear differential operator $\mathcal D$, the integral reduces to a factor of one-half.

Let the components of $\Phi$ have a common parity $p\in\{0,1\}$, such that $\Phi_A\Phi_B=(-1)^p\Phi_B\Phi_A$. Here reality of odd components does not imply that they are ordinary real numbers. For constant real matrices $A^\mu$, $B$, and $K$, let
\begin{equation}
 \mathcal D=A^\mu\partial_\mu+B,\qquad S_K=\frac12\int d^Dx\,\Phi^\Tr K\mathcal D\Phi ~~.
\end{equation}
Moving the variations to the left and integrating by parts gives
\begin{equation}
\delta S_K=\frac12\int d^Dx\,\delta\Phi^\Tr\left[K\mathcal D+(-1)^p(K\mathcal D)^*\right]\Phi ~~,
\end{equation}
where $*$ denotes formal transpose, including integration by parts, not complex conjugation. Thus the candidate reproduces $K\mathcal D\Phi=0$ precisely when
\begin{equation}
 (KA^\mu)^\Tr=(-1)^{p+1}KA^\mu,\qquad (KB)^\Tr=(-1)^p KB ~~.
 \label{helm}
\end{equation}
A nonsingular $K$ guarantees equivalence to the original equations. We restrict the classification to constant multipliers and local quadratic actions on the original minimal field content. Overall nonzero normalization factors do not alter the variational test.

\subsection{The simplest temporal observation}
$~~~~~$ Consider a single real variable $\psi(t)$ and the illustrative first-order equation
\begin{equation}
 \dot\psi-M_0\psi=0 ~~.
\end{equation}
This is a toy equation, not a consistent isolated massive Lorentzian chiral Dirac equation. Its Vainberg candidate is
\begin{equation}
 S=\frac12\int dt\,(\psi\dot\psi-M_0\psi^2) ~~.
\end{equation}
At this point, it is useful to give definitions of even and odd variables.  We may define a variable denoted by $B(t)$ as an even variable if it satisfies the
condition
\begin{equation}
B(t_1) \, B(t_2) ~=~ + \, B(t_2) \, B(t_1) ~~.
 \label{boson}
\end{equation}
A variable denoted by $F(t)$ is an odd variable if it satisfies the
condition
\begin{equation}
F(t_1) \, F(t_2) ~=~ - \, F(t_2) \, F(t_1) ~~.
 \label{fermion}
\end{equation}
Variables satisfying the first condition are typically referred to as ``bosons,'' while those satisfying the second are referred to as ``fermions.''  Bosons are even variables
while fermions are odd variables.  Taking the limit as $t_2$ approaches $t_1$, we see that the square of an odd variable must necessarily vanish.  We can also learn 
something more interesting.

This begins by setting $t_1=t$ and $t_2=t+\epsilon$ in Eqs.~\eqref{boson} and \eqref{fermion}, where $\epsilon$ is an infinitesimal ordinary commuting parameter.  Using the first-order Taylor series expansions
\begin{equation}
\begin{aligned}
 B(t+\epsilon)&=B(t)+\epsilon\dot B(t)+\mathcal O(\epsilon^2) ~~,\\
 F(t+\epsilon)&=F(t)+\epsilon\dot F(t)+\mathcal O(\epsilon^2) ~~,
\end{aligned}
\end{equation}
we find
\begin{equation}
\begin{aligned}
 B(t)\big[B(t)+\epsilon\dot B(t)\big]
 &=+\big[B(t)+\epsilon\dot B(t)\big]B(t)+\mathcal O(\epsilon^2) ~~,\\
 F(t)\big[F(t)+\epsilon\dot F(t)\big]
 &=-\big[F(t)+\epsilon\dot F(t)\big]F(t)+\mathcal O(\epsilon^2) ~~.
\end{aligned}
\end{equation}
Expanding the products without changing the order of the factors yields
\begin{equation}
\begin{aligned}
 B^2(t)+\epsilon B(t)\dot B(t)
 &=B^2(t)+\epsilon\dot B(t)B(t)+\mathcal O(\epsilon^2) ~~,\\
 F^2(t)+\epsilon F(t)\dot F(t)
 &=-F^2(t)-\epsilon\dot F(t)F(t)+\mathcal O(\epsilon^2) ~~.
\end{aligned}
\end{equation}
Equating coefficients of the zeroth and first powers of $\epsilon$, we obtain
\begin{equation}
\begin{aligned}
 B^2(t)&=B^2(t), & B(t)\dot B(t)&=+\dot B(t)B(t) ~~,\\
 F^2(t)&=0, & F(t)\dot F(t)&=-\dot F(t)F(t) ~~.
\end{aligned}
\end{equation}
Now apply the ordinary product rule (the time derivative preserves parity) to the squares of these variables:
\begin{equation}
\begin{aligned}
 \frac{d}{dt}\big[B^2(t)\big]
 &=\dot B(t)B(t)+B(t)\dot B(t)=2B(t)\dot B(t) ~~,\\
 \frac{d}{dt}\big[F^2(t)\big]
 &=\dot F(t)F(t)+F(t)\dot F(t)=0 ~~.
\end{aligned}
\end{equation}
Thus, we are led to the two distinct consequences
\begin{equation}
B(t)\dot B(t)=\frac12\frac{d}{dt}\big[B^2(t)\big] ~~,
\qquad
F(t)\dot F(t)=-\dot F(t)F(t) ~~.
\label{ACF}
\end{equation}
The first relation expresses the diagonal kinetic bilinear for an even variable as a total time derivative.  The second relation does not require the diagonal kinetic bilinear for an odd variable to vanish, even though $F^2(t)=0$.  Furthermore, two different odd functions $F$ and ${\tilde F}$ necessarily satisfy the equation 
\begin{equation}
F(t) {\tilde F}(t)=- {\tilde F}(t)F(t) ~~,
\end{equation}
so that choosing ${\tilde F}$ = ${\dot F}$ shows the consistency of the last result in (\ref{ACF}).

For an even variable, $\psi\dot\psi=\frac12\partial_t(\psi^2)$ and the kinetic term is a boundary contribution. For an odd variable, $\psi^2=0$ but $\psi\dot\psi$ need not vanish. The even action produces only the mass contribution to the equation; the odd action produces only its derivative contribution. The massive single-variable equation is not recovered in either case by this pairing. The elementary observation is that a diagonal first-order kinetic bilinear has radically different variational properties for the two parities.

\section{The two-dimensional Majorana--Dirac equation}
\subsection{Temporal reduction}
We adopt $\eta^{\mu\nu}=\mathrm{diag}(-1,+1)$ and real gamma matrices
\begin{equation}
 \gamma^0=\begin{pmatrix}0&1\\-1&0\end{pmatrix},\qquad
 \gamma^1=\begin{pmatrix}0&1\\1&0\end{pmatrix},\qquad
 \gamma^5=\gamma^0\gamma^1=\begin{pmatrix}1&0\\0&-1\end{pmatrix} ~~.
\end{equation}
They obey $\{\gamma^\mu,\gamma^\nu\}=2\eta^{\mu\nu}\mathbf1$. The real Majorana equation and its equivalent form are
\begin{equation}
 (\gamma^\mu\partial_\mu+M_0)\Psi=0,\qquad
 (\partial_t-\gamma^5\partial_x-M_0\gamma^0)\Psi=0 ~~.
\end{equation}
With $\Psi=(\psi_+,\psi_-)^\Tr$, the restriction $\partial_x\Psi=0$ gives
\begin{equation}
 \dot\psi_+-M_0\psi_-=0,\qquad \dot\psi_-+M_0\psi_+=0 ~~.
 \label{temporal}
\end{equation}
The two chiralities must remain coupled in the massive theory. Each component satisfies $\ddot\psi_\pm+M_0^2\psi_\pm=0$.

The direct Vainberg candidate is
\begin{equation}
 S=\frac12\int dt\,[\psi_+\dot\psi_++\psi_-\dot\psi_- -M_0(\psi_+\psi_--\psi_-\psi_+)] ~~.
\end{equation}
For even components this is entirely a boundary term. For odd components it becomes
\begin{equation}
 S_1=\int dt\,[\tfrac12\psi_+\dot\psi_++\tfrac12\psi_-\dot\psi_--M_0\psi_+\psi_-] ~~.
\end{equation}
In particular, the second independent real odd component permits a nonzero mass bilinear, as is familiar in one-dimensional supersymmetric mechanics. Direct variation gives
\begin{equation}
 \delta S_1=\int dt\,[\delta\psi_+(\dot\psi_+-M_0\psi_-)+\delta\psi_-(\dot\psi_-+M_0\psi_+)] ~~.
\end{equation}
However, a different pairing gives an even action for the same temporal equations:
\begin{equation}
 S_0=\int dt\,[\tfrac12(\psi_-\dot\psi_+-\psi_+\dot\psi_-)-\tfrac12M_0(\psi_+^2+\psi_-^2)] ~~.
\end{equation}
It is important not to mistake the failure of the direct pairing for the failure of all possible pairings.

\subsection{Restoring the spatial derivative}
For the full equation the odd action becomes
\begin{equation}
 S_1=\int dtdx\,[\tfrac12\psi_+(\partial_t-\partial_x)\psi_++\tfrac12\psi_-(\partial_t+\partial_x)\psi_--M_0\psi_+\psi_-] ~~.
\end{equation}
Can an even action be recovered by a constant nonsingular multiplier? The time derivative in Eq.~\eqref{helm} requires $K^\Tr=-K$ for even fields. Thus $K=k\gamma^0$. The spatial derivative additionally requires $K\gamma^5$ to be antisymmetric. But $K\gamma^5=-k\gamma^1$ is symmetric. Therefore $k=0$, regardless of mass. No nonsingular even multiplier exists. For odd fields, $K$ is symmetric and commutes with $\gamma^5$, hence diagonal; if $M_0\ne0$ the mass condition further requires it to commute with $\gamma^0$, so $K=a\mathbf1_2$. If $M_0=0$, both diagonal entries may be chosen independently, provided neither vanishes. In this minimal two-dimensional example, the restoration of spatial dependence removes the even temporal alternative.

\section{Extension to four dimensions}
\subsection{Dirac operator and the direct action}
With $\eta^{\mu\nu}=\mathrm{diag}(-1,+1,+1,+1)$, choose the real gamma matrices in Appendix~\ref{app}. In particular, $(\gamma^0)^\Tr=-\gamma^0$ and $(\gamma^i)^\Tr=\gamma^i$. Define
\begin{equation}
 \alpha^i=-\gamma^0\gamma^i,\qquad \beta=\gamma^0,\qquad
 \mathcal D=\partial_t+\alpha^i\partial_i-M_0\beta ~~.
\end{equation}
Then the matrices $\alpha^i$ are symmetric, $\beta$ is antisymmetric, $\{\alpha^i,\alpha^j\}=2\delta^{ij}$, $\{\alpha^i,\beta\}=0$, and $\beta^2=-\mathbf1_4$. Multiplication by $-\gamma^0$ relates $\mathcal D\Psi=0$ to the covariant Dirac equation. For the direct pairing,
\begin{equation}
 S=\frac12\int d^4x\,[\Psi^\Tr\dot\Psi+\Psi^\Tr\alpha^i\partial_i\Psi-M_0\Psi^\Tr\beta\Psi] ~~.
\end{equation}
For commuting components, the derivative contributions are divergences and the mass bilinear vanishes. For odd components the action produces $\mathcal D\Psi=0$. A physical Hermitian odd action includes an overall factor of $i$ (with normalization fixed in quantization); the real algebraic variational conditions are unchanged.

\subsection{Classification of constant multipliers}
Equation~\eqref{helm} implies for both parity assignments
\begin{equation}
 K^\Tr=(-1)^{p+1}K,\qquad [K,\alpha^i]=0,\qquad M_0[K,\beta]=0 ~~.
 \label{commutant}
\end{equation}
Using the explicit matrices of Appendix~\ref{app}, the spatial commutant consists of
\begin{equation}
 K=a\mathbf1_4+bJ,\qquad J=\sigma^3\otimes(i\sigma^2)=-\gamma^0\gamma^1\gamma^2\gamma^3 ~~,
\end{equation}
where $J^\Tr=-J$, $J^2=-\mathbf1_4$, $[J,\alpha^i]=0$, and $\{J,\beta\}=0$. For odd components symmetry requires $b=0$. For even components antisymmetry requires $a=0$; if $M_0\ne0$ the mass condition then requires $b=0$. The allowed spaces are thus
\begin{equation}
\begin{array}{c|cc}
 & M_0=0 & M_0\ne0\\\hline
 p=0 & \mathbb R J & \{0\}\\
 p=1 & \mathbb R\mathbf1_4 & \mathbb R\mathbf1_4
\end{array} ~~.
\end{equation}
Any nonzero element of each one-dimensional space is nonsingular. The massive minimal four-dimensional spinor selects odd parity within the stated class of actions. In contrast, the massless equation admits an even realization. This qualification is essential, since massless spin-one-half particles also obey Fermi--Dirac statistics.

\section{The massless commuting realization and energy positivity}
\subsection{Hamiltonian analysis}
For $M_0=0$ and $K=J$, the real even action is
\begin{equation}
 S_0=\frac12\int d^4x\,[\Psi^\Tr J\dot\Psi+\Psi^\Tr J\alpha^i\partial_i\Psi] ~~.
\end{equation}
The nonsingular antisymmetric matrix $J$ supplies the first-order symplectic structure. The canonical momenta $\Pi_A=\frac12\Psi_B J_{BA}$ are constrained, and the Hamiltonian on the reduced phase space is
\begin{equation}
 H_0=-\frac12\int d^3x\,\Psi^\Tr J\alpha^i\partial_i\Psi ~~.
\end{equation}
Take a periodic spatial box of volume $V$, and a wave number $k>0$ compatible with its periodicity in the $z$ direction. Let $\alpha^3u_s=su_s$, $u_s^\Tr u_s=1$, where $s=\pm1$. Since $J$ commutes with $\alpha^3$, the real field
\begin{equation}
 \Psi_s(t,z)=A[u_s\cos(kz-skt)+Ju_s\sin(kz-skt)] ~~,
\end{equation}
is an exact solution of $\dot\Psi+\alpha^3\partial_z\Psi=0$. Indeed,
\begin{equation}
 \partial_z\Psi_s=kJ\Psi_s,\quad \partial_t\Psi_s=-skJ\Psi_s,\quad \Psi_s^\Tr\Psi_s=A^2 ~~.
\end{equation}
It follows that
\begin{equation}
 H_s=\frac12sVkA^2 ~~.
\end{equation}
The negative branch has arbitrarily negative energy as the real amplitude increases. The overall sign of the action only interchanges the two branches. The same conclusion holds for every nonzero even multiplier $bJ$. Thus the unrestricted local massless even theory has no lower energy bound. Restricting to selected Fourier modes would change the assumed field theory.

\subsection{From classical parity to quantum statistics}
The classical energy constructed from odd variables is not an ordered real number, so numerical positivity must not be imposed on it directly. Instead the odd action, with its Hermitian normalization, leads through standard graded canonical quantization to the canonical anticommutation relations. To illustrate the distinction, consider an oscillator of frequency $\omega>0$ with a negative-frequency contribution $-\omega dd^\dagger$. With ordinary bosonic commutators and positive-norm oscillator states, normal ordering yields $-\omega d^\dagger d$, which is unbounded below. With $\{d,d^\dagger\}=1$, the corresponding normal-ordered expression is $+\omega d^\dagger d$. The canonical fermionic relations also include $\{d^\dagger,d^\dagger\}=0$, so $(d^\dagger)^2=0$. The occupation numbers are zero and one. This illustration uses the conventional free-field mode quantization, not a derivation of its axioms from classical calculus. In a Majorana field, particle and antiparticle are not independent species; the oscillator argument refers to independent physical modes after imposing the Majorana condition.

\section{A general algebraic formulation}
For a first-order system with constant matrices $A^\mu,B$, define the real vector space
\begin{equation}
 \mathfrak V_p=\{K:(KA^\mu)^\Tr=(-1)^{p+1}KA^\mu,\ (KB)^\Tr=(-1)^pKB\} ~~.
\end{equation}
The linear equations can be solved for a basis of $\mathfrak V_p$. One then asks whether the determinant polynomial on this space is identically zero. An affirmative answer to the existence question requires a nonsingular member, not merely a nonzero member. The examples of this paper give the following dimensions (the massive cases assume $M_0\ne0$):
\begin{center}
\begin{tabular}{lcc}\toprule
System & $\dim\mathfrak V_0$ & $\dim\mathfrak V_1$\\\midrule
1D temporal pair, massive & 1 & 1\\
2D Majorana, massless & 0 & 2\\
2D Majorana, massive & 0 & 1\\
4D Majorana, massless & 1 & 1\\
4D Majorana, massive & 0 & 1\\\bottomrule
\end{tabular}
\end{center}
This suggests an algorithmic inverse-variational test in which the parity is not fixed at the outset. The scalar toy model is deliberately excluded from the table because its massive equation has no nonsingular multiplier of either parity. The test does not itself determine the spin of the field or the admissibility of its quantum representation.

\section{Conclusion and possible future pathways}
The essential observation of this work is elementary: $\psi\dot\psi$ is a total derivative for an ordinary real commuting variable, whereas it may be a genuine kinetic term for an odd variable. Applying the inverse variational construction to a real spinor exposes this distinction before quantization. Restoring the spatial derivatives and classifying admissible multipliers gives the stronger results in two and four dimensions. In four dimensions a massless even exception survives the variational test but fails the energy-stability test.

The results are restricted to free minimal real spinors, local quadratic first-order actions, constant nonsingular multipliers, and the ordinary unrestricted space of real field configurations. They do not exclude commuting classical spinor wavefunctions, alternative higher-order or nonlocal actions, additional independent fields, or enlarged internal representations. For example, doubling the field content can change the symmetry of available invariant pairings. Nor do the results establish the general quantum spin--statistics theorem, which addresses locality, positive norms, covariance and other assumptions. The quantum step employs the usual graded canonical quantization.

The perspective differs from the quantum action-principle treatments of Schwinger and Sudarshan in taking the equations of motion as the starting data. Whether the precise multiplier classification and energy test have appeared together previously is a question for further bibliographic investigation; no priority claim is made here. Future pathways include arbitrary-dimensional Clifford algebras, integer-spin systems, and an analysis of the role of multipliers in theories with gauge redundancy or internal multiplicity. The immediate pedagogical purpose is more modest: to illuminate why the algebra of a minimal real spinor is naturally tied to its variational dynamics, and how related observations can contribute to an answer to Feynman's puzzle.

Throughout the investigations presented in this work, we have restricted the parameter $p$, appearing in the interchange relation
\begin{equation}
 \Phi_A\Phi_B=(-1)^p\Phi_B\Phi_A ~~,
\end{equation}
to the two discrete values $p=0$ and $p=1$. However, developments in theoretical physics initiated during the latter portion of the twentieth century suggest another possible pathway for extending the investigations presented herein. These developments, associated with the works of Leinaas and Myrheim and subsequently Wilczek, led to the introduction of the concept of \emph{anyons} --- entities whose statistical properties are neither those of bosons nor those of fermions \cite{LeinaasMyrheim,Wilczek,GreiterWilczek}.

One might contemplate generalizing the interchange relation according to
\begin{equation}
 \Phi_A\Phi_B=\exp(i\pi p)\Phi_B\Phi_A ~~,
\end{equation}
where $p$ is permitted to take continuous values between zero and one. Such a generalization, however, requires a fundamental modification of the notion of interchange utilized in the present work. In particular, the distinction between clockwise and counterclockwise interchange in two spatial dimensions, and the associated replacement of the permutation group by the braid group, must be taken into account.

This observation raises an interesting question. Is it possible to construct a generalization of the Vainberg methodology, together with its associated Helmholtz integrability conditions, that accommodates such a continuous statistical parameter? If so, might the requirement of variational integrability provide information about the admissible statistical properties of dynamical variables in three-dimensional spacetime, in a manner analogous to that investigated herein for bosonic and fermionic variables? We leave the exploration of this possibility to future investigations.

\section*{Acknowledgments}
The research of S.J.G. is currently supported in part by the Clark Leadership Chair in Science endowment at the University of Maryland--College Park and the Army Research Office under Contract WNW911NF2520117. S.J.G. thanks ChatGPT (OpenAI) for assistance in literature searches, checking and extending the mathematical derivations, and preparing and editing the manuscript.

S.J.G. further thanks the humans whose contributions to large language models such as ChatGPT often go unrecognized, including quality control workers, content moderators, and fellow scholars.

\appendix
\section{Gamma matrix conventions and the spatial commutant}\label{app}
Define
\begin{equation}
 i\sigma^2=\begin{pmatrix}0&1\\-1&0\end{pmatrix},\qquad \sigma^1=\begin{pmatrix}0&1\\1&0\end{pmatrix},\qquad \sigma^3=\begin{pmatrix}1&0\\0&-1\end{pmatrix} ~~.
\end{equation}
A real representation of the four-dimensional Clifford algebra is
\begin{equation}
 \gamma^0=i\sigma^2\otimes\mathbf1_2,\quad \gamma^1=\sigma^1\otimes\mathbf1_2,\quad
 \gamma^2=\sigma^3\otimes \sigma^1,\quad \gamma^3=\sigma^3\otimes \sigma^3 ~~.
\end{equation}
The corresponding matrices are
\begin{equation}
 \alpha^1=-\sigma^3\otimes\mathbf1_2,\quad \alpha^2=\sigma^1\otimes \sigma^1,\quad \alpha^3=\sigma^1\otimes \sigma^3,\quad \beta=i\sigma^2\otimes\mathbf1_2 ~~.
\end{equation}
The commutator with $\alpha^1$ forces $K=\mathrm{diag}(P,Q)$ with two real $2\times2$ blocks. The other two commutators imply
\begin{equation}
 Q=\sigma^1 P\sigma^1=\sigma^3 P\sigma^3 ~~.
\end{equation}
Since $\sigma^1\sigma^3=-i\sigma^2$ and $\sigma^3\sigma^1=i\sigma^2$, this is equivalent to $[P,i\sigma^2]=0$. Hence $P=a\mathbf1_2+b(i\sigma^2)$ and $Q=a\mathbf1_2-b(i\sigma^2)$. Thus $K=a\mathbf1_4+b\sigma^3\otimes(i\sigma^2)$. The matrix $J=\sigma^3\otimes(i\sigma^2)$ also equals $-\gamma^0\gamma^1\gamma^2\gamma^3$; with the chosen definition of $\alpha^i$ it is $\alpha^1\alpha^2\alpha^3$. This sign convention does not affect the multiplier space. Since $J$ anticommutes with $\beta$, the massive commutant reduces to scalar multiples of the identity.

\end{document}